\documentclass[aps,prl,reprint,superscriptaddress,longbibliography]{revtex4-2}
\usepackage{color}
\usepackage{amsmath,amssymb,graphicx,bm}
\usepackage[colorlinks=true,citecolor=blue,linkcolor=blue,hypertexnames=false,urlcolor=blue]{hyperref}
\begin{document}
% \title{Exact Anomalous Mobility Edges in Relaxation Spectra and Anomalous Transport in Dephased Quasicrystals}
\title{Exact Anomalous Mobility Edges and Spectral Gap Reversal in Dephased Mosaic Quasicrystals}
\author{Xiang-Ping Jiang}\affiliation{School of Physics, Hangzhou Normal University, Hangzhou, Zhejiang 311121, China}
\author{Kaiyuan Cao}\affiliation{College of Physics Science and Technology, Yangzhou University, Yangzhou 225002, China}
\author{Lijiong Shen}\affiliation{School of Physics, Hangzhou Normal University, Hangzhou, Zhejiang 311121, China}
\author{Hongsheng Hou}\affiliation{School of Physics, Hangzhou Normal University, Hangzhou, Zhejiang 311121, China}
\author{Lei Pan}\email{panlei@nankai.edu.cn}\affiliation{School of Physics, Nankai University, Tianjin 300071, China}
\date{December 30, 2026}

\begin{abstract}
Dephasing can suppress coherent localization, yet its role in shaping localization transitions in relaxation spectra remains poorly
understood. Here, we uncover exact anomalous mobility edges and transport-controlled spectral gap reversal in dephased mosaic quasicrystals.
In the strong-dephasing regime, the correlated structure of the effective relaxation generator enables an exact determination of the
spectral Lyapunov exponent and reveals distinct critical scaling laws for singular and regularized hopping modulations. The singular
modulation supports critical and exponentially localized relaxation modes while suppressing normal diffusion through a divergent mean
bond resistance. Removing the hopping zeros restores diffusion with an analytically determined diffusivity. Remarkably, the competition
between the diffusivity and the uniform transition rate determines which side of a distinguished relaxation eigenvalue is gapped.
This spectral gap reversal can occur without shifting the Lyapunov threshold or inducing a transport transition. Our findings reveal
a distinct mechanism for spectral reconstruction and clarify the interplay between spectral localization and macroscopic transport
in dissipative quasicrystals.
\end{abstract}

\maketitle

%%%%%%%%%%%%%%%%%%%%%%%%%%%%%%%%%%%%%%%%%%%%%%%%%%%%%%%%%%%%%%%%%%%%%%%%%%%%%%%%%%%%%%%%%%%%%%%%%%%%%%%%%%%%%%

\emph{Introduction.---}
Anderson localization establishes a fundamental connection between the spatial structure of eigenstates and transport in disordered quantum
systems \cite{anderson1958absence,abrahams1979scaling,evers2008anderson}. Quasiperiodic lattices provide a paradigmatic setting for exploring
this connection, allowing energy-dependent localization transitions even in one dimension
\cite{aubry1980analyticity,modugno2009exponential,biddle2009localization,boers2007mobility}. Mobility edges separating extended and exponentially
localized states have been identified in bichromatic potentials \cite{biddle2010pre,li2017mobility,luschen2018single,sarma1988mobility},
generalized quasiperiodic models \cite{liu2020generalized,dwiputra2022single,deng2019one,ganeshan2015nearest}, and coupled or dimerized lattices
\cite{rossignolo2019localization,padhan2022emergence,roy2021reentrant,han2022dimerization}. Exact mobility edges have been established through
mosaic modulation \cite{wang2020one,zhang2022anderson,xia2025coexistence}, generalized dualities
\cite{vu2023generic,wang2021duality,gonccalves2022hidden,hu2025hidden}, and quasiperiodic approximants
\cite{borgnia2022rational,borgnia2023localization,gonccalves2023renormalization}. Beyond conventional mobility edges, anomalous mobility edges
(AMEs) separate critical states with nontrivial spatial scaling from exponentially localized states
\cite{zhou2023exact,zhang2022lyapunov,liu2022anomalous,zhang2022proposed}. Critical states and AMEs have also been explored in coupled chains,
flat-band systems, and higher-dimensional quasicrystals \cite{lin2023general,lee2023critical,ahmed2022flat,wang2025family,duncan2023critical,lu2025exact},
revealing distinctive dynamical signatures \cite{xu2021dynamical,zhai2022nonequilibrium,xu2020dynamical,nair2023emergent,weidemann2021coexistence}
and attracting experimental interest \cite{li2023observation,huang2026observation,qin2026observation}. Recent studies have further classified
the coexistence of extended, critical, and localized states in quasiperiodic spectra \cite{zhou2026fundamental,wei2026seven}.

\begin{figure}[!t]
    \centering
    \includegraphics[width=\columnwidth]{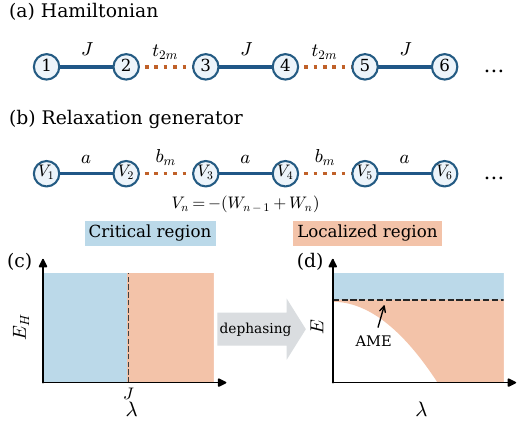}
    \caption{Dephasing-induced anomalous mobility edge in an off-diagonal mosaic quasicrystal. (a) Coherent Hamiltonian with uniform
    intracell hopping $J$ and quasiperiodic intercell hopping $\lambda_{2j}$. (b) Effective population generator with squared
    hopping amplitudes and correlated diagonal terms. (c) Energy-independent localization transition at $\lambda=J$ in the
    Hamiltonian spectrum. (d) Anomalous mobility edge at $E_*=-4J^2/\gamma$ in the relaxation spectrum at $\eta=0$.
    Blue and orange denote critical and localized regimes, respectively, while white indicates the absence of spectral support.}
    \label{f1}
\end{figure}

Environmental coupling provides additional mechanisms for controlling localization and transport. Engineered dissipation can induce
or suppress localization and select spatially localized stationary states
\cite{yusipov2017localization,vershinina2017control,yusipov2018quantum,longhi2023anderson,liu2024dissipation,roy2025aperiodic,tao2026dissipation},
with dissipative localization transitions also reported in three-dimensional disordered systems and flat bands
\cite{yang2025dissipation,xu2026dissipation}. Environmental fluctuations can substantially alter transport in disordered and quasiperiodic
lattices \cite{huse2015localized,purkayastha2017nonequilibrium,lacerda2021dephasing,dwiputra2021environment,chiaracane2022dephasing}. Although
local dephasing drives connected finite single-particle systems toward a uniform stationary density, localization can persist in their
decaying modes \cite{longhi2024dephasing,klausen2025echo,chen2026tunabledephasing}. Conventional and anomalous mobility edges have been
numerically identified in dephased dimerized chains \cite{tao2026dephasing}, while anomalous edges can also emerge through bound-state
formation in emitter arrays \cite{cui2026anomalous}. Recent work has shown that zeros of quasiperiodic hopping amplitudes induce subdiffusion
through a divergent mean bond resistance \cite{thomas2026onset}. However, exact analytical descriptions of dephasing-induced AMEs remain
limited, and how macroscopic transport governs the spectral structure at finite decay rates remains largely unexplored.

Here, we establish exact AMEs and reveal a transport-controlled mechanism for spectral gap reversal in dephased mosaic quasicrystals.
Local dephasing converts the energy-independent localization transition of the coherent Hamiltonian into a relaxation-rate-dependent
localization boundary [Fig.~\ref{f1}]. In the strong-dephasing regime, we derive the exact spectral Lyapunov exponent, obtain a mobility
threshold independent of the modulation strength, and identify distinct Lyapunov scaling laws for singular and regularized hopping
modulations. Furthermore, we establish a quantitative connection between the macroscopic diffusivity and the asymmetric spectral support
around a distinguished relaxation eigenvalue. The spectral gap reverses when the diffusivity crosses the uniform transition rate,
even at a fixed Lyapunov threshold and entirely within the diffusive regime. These results reveal a mechanism for spectral reconstruction
without shifting the localization boundary, linking macroscopic transport to the finite-rate structure of relaxation spectra.

\emph{Model and effective generator.---}
We consider a one-dimensional off-diagonal mosaic quasicrystal described by the single-particle Hamiltonian
\begin{equation}
    H=\sum_{n=1}^{L-1}t_n\left(|n\rangle\langle n+1|+\mathrm{H.c.}\right),
    \label{eq:Hamiltonian}
\end{equation}
with alternating hopping amplitudes
\begin{equation}
    t_{2m-1}=J,\qquad t_{2m}=2\lambda\cos(4\pi\alpha m+\phi).
    \label{eq:hopping}
\end{equation}
Here, $J$ is the uniform intracell hopping, $\lambda$ is the quasiperiodic modulation strength, $\alpha=(\sqrt{5}-1)/2$ is the irrational
modulation frequency, and $\phi$ is a global phase. We impose open boundary conditions with $L=2N$ sites forming $N$ complete dimers
[Fig.~\ref{f1}(a)]. The coherent Hamiltonian exhibits an energy-independent transition between critical and exponentially localized
eigenstates at $\lambda=J$ [Fig.~\ref{f1}(c)].

Under local number dephasing, the dynamics is governed by the Lindblad master equation~\cite{lindblad1976generators}
\begin{equation}
    \frac{d\rho}{dt}=-i[H,\rho]
    +\gamma\sum_{n=1}^{L}\left(
    \ell_n\rho\ell_n-\frac{1}{2}\{\ell_n,\rho\}
    \right),
    \label{eq:Lindblad}
\end{equation}
where $\rho$ is the single-particle density matrix, $\gamma$ is the dephasing rate, and $\ell_n=|n\rangle\langle n|$ are the local dephasing
operators. In the strong-dephasing regime, $\gamma\gg\max_n|t_n|$, coherences decay much faster than populations $p_n=\rho_{nn}$.
To leading order in the hopping-to-dephasing ratio, the nearest-neighbor coherence obeys
\begin{equation}
    \dot{\rho}_{n,n+1}=-\gamma\rho_{n,n+1}
    +it_n(p_n-p_{n+1}).
    \label{eq:coherence}
\end{equation}
Adiabatic elimination of the coherences yields the effective population dynamics $\dot{\bm p}=M\bm p$, with
\begin{align}
    M_{n,n+1}&=M_{n+1,n}=W_n=\frac{2t_n^2}{\gamma},\\
    M_{nn}&=-(W_{n-1}+W_n),
    \label{eq:effectiveM}
\end{align}
where $W_0=W_L=0$. The intracell and intercell transition rates are
\begin{equation}
    a=\frac{2J^2}{\gamma},\qquad
    b_m=\frac{8\lambda^2}{\gamma}\cos^2(4\pi\alpha m+\phi).
    \label{eq:rates}
\end{equation}
All rates are expressed in their original physical units. Unlike the coherent Hamiltonian, the effective generator has correlated
diagonal and off-diagonal elements imposed by population conservation [Fig.~\ref{f1}(b)]. This correlated structure underlies the exact
AME derived below.

The generator $M$ is real symmetric and negative semidefinite, as follows from $-\bm u^\dagger M\bm u=\sum_{n=1}^{L-1}W_n|u_{n+1}-u_n|^2$.
Its eigenmodes satisfy $M\bm\psi^{(k)}=E_k\bm\psi^{(k)}$, with relaxation eigenvalues $E_1\leq E_2\leq\cdots\leq E_L=0$ and decay rates
$-E_k$. For a connected chain, the unique stationary population is uniform, $p_n^{\mathrm{ss}}=1/L$, and localization therefore concerns
the decaying modes. In contrast to non-Hermitian quasicrystals, where localization transitions can accompany changes in spectral reality
and topology \cite{longhi2019metal,longhi2019topological,liu2020non,zeng2020winding,chen2022breakdown} or give rise to complex-energy mobility
edges \cite{liu2021exacta,liu2021exactb,wang2024exact,jiang2024exact1,jiang2025localization,jiang2024exact}, the effective relaxation spectrum
remains real. Nevertheless, local dephasing converts the energy-independent localization transition of the coherent Hamiltonian into
a relaxation-rate-dependent transition between critical and exponentially localized modes [Fig.~\ref{f1}(d)].

\begin{figure*}[t]
    \centering
    \includegraphics[width=\textwidth]{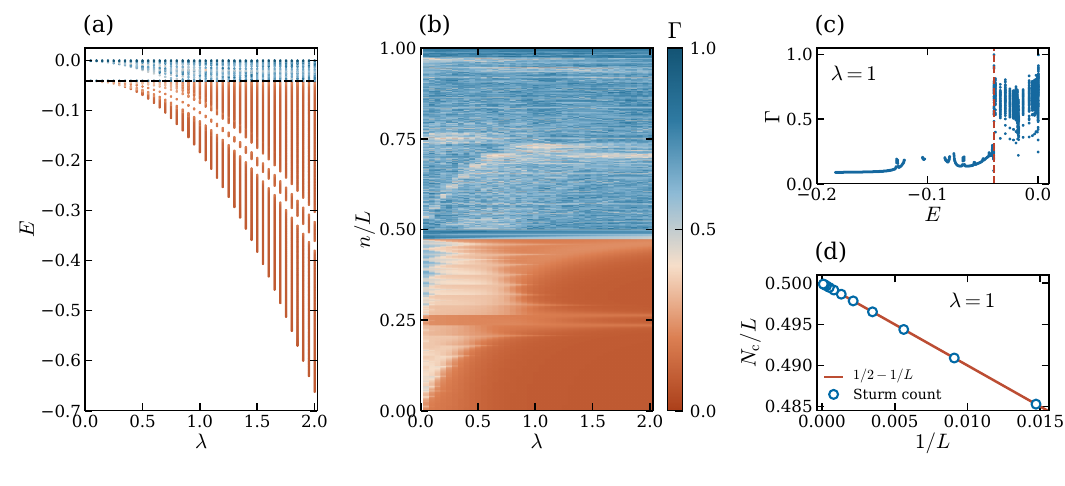}
    \caption{Anomalous mobility edge in the relaxation spectrum. (a) Relaxation eigenvalues and (b) normalized eigenmode index $n/L$
    as functions of $\lambda$ for $L=2584$, colored by the finite-size fractal indicator $\Gamma=-\ln(\sum_j|\psi_j|^4)/\ln L$.
    (c) Energy-resolved $\Gamma$ at $\lambda=1$. Dashed lines in (a) and (c) indicate the exact threshold $E_*=-4J^2/\gamma$.
    (d) Fraction of modes in the critical spectral sector $E_*<E<0$ at $\lambda=1$. Symbols denote numerical results, and the solid
    line represents $N_{\mathrm c}/L=1/2-1/L$, excluding the pinned and stationary modes from $N_{\mathrm c}$.
    Other parameters are $J=1$, $\gamma=100$, and $\eta=\phi=0$.}
    \label{f2}
\end{figure*}

\emph{Exact anomalous mobility edge and spectral criticality.---}
To characterize localization in the relaxation spectrum, we introduce a regularization parameter $\eta\geq0$ through
$t_{2m}^2=4\lambda^2(\cos^2\theta_m+\eta^2)$, where $\theta_m=4\pi\alpha m+\phi$. The intercell transition rate becomes
$b_m=8\lambda^2(\cos^2\theta_m+\eta^2)/\gamma$. The singular limit $\eta=0$ allows arbitrarily weak bonds, whereas $\eta>0$ removes the
hopping zeros for $\lambda\neq0$. Under the unitary transformation $U_{2m-1,2m-1}=U_{2m,2m}=(-1)^{m-1}$, the bulk generator
$U^\dagger(M+aI)U$ has uniform hopping $a$ between neighboring pairs, with both diagonal elements and the hopping within each pair
$(2m,2m+1)$ equal to $-b_m$. This recovers the correlated matrix structure of Ref.~\cite{zhou2023exact} at the shifted spectral parameter
$\varepsilon=E+a$. However, the squared hopping modulation introduces a constant component and a doubled harmonic, requiring a distinct
analytical treatment of the LE.

For $E$ in the infinite-chain spectrum, we obtain the exact Lyapunov exponent (LE) per lattice site,
\begin{equation}
    \mathcal L_\eta(E)=\frac{1}{2}
    \left[g(E)-2\operatorname{arsinh}\eta\right]_+,
    \label{le}
\end{equation}
where $g(E)=\operatorname{arcosh}\max(1,|1+E/a|)$ and $[x]_+=\max(x,0)$. The derivation in the Supplemental Material employs phase
complexification, the degree of the analytic cell transfer matrix, and the spectral criterion for dominated splitting
\cite{avila2015global,ajs,marx,jitomirskaya2012analytic}. Equation~(\ref{le}) yields the exact LE threshold
\begin{equation}
    E_{\mathrm{th}}=-2a(1+\eta^2),\qquad
    E_*=-2a=-\frac{4J^2}{\gamma},
    \label{eq:threshold}
\end{equation}
separating positive-LE spectral points at $E<E_{\mathrm{th}}$ from zero-LE spectral points at $E\geq E_{\mathrm{th}}$. The threshold is
independent of the modulation strength $\lambda$ for $\lambda\neq0$. At $\eta=0$, it coincides with $E_*$, giving $E_*=-0.04$ for
$J=1$ and $\gamma=100$, as shown in Fig.~\ref{f2}.

The relaxation eigenvalue $E_*$ corresponds to an exact extended mode with normalized components
$u_{2m-1}=-u_{2m}=(-1)^{m-1}/\sqrt L$. Its population gradient vanishes across every modulated bond, yielding $M\bm u=E_*\bm u$
independently of the intercell transition rates. For strictly positive rates, the discrete Sturm oscillation theorem gives $E_N=E_*$,
with $N-1$ eigenvalues on either side after excluding the pinned and stationary modes. At $\eta=0$, the fraction of modes in the sector
$E_*<E<0$ is therefore exactly $N_{\mathrm c}/L=1/2-1/L$, consistent with Fig.~\ref{f2}(d). The positive- and zero-LE sectors each
carry one-half of the bulk density-of-states weight in the thermodynamic limit, provided that there is no spectral atom at $E_*$.
The pinned mode can be selectively excited by preparing $p_n(0)=(1+c\sqrt L u_n)/L$, with $|c|\leq1$, yielding the population contrast
$\sqrt L\,\bm u^T\bm p(t)=c\exp(E_*t)$.

Figures~\ref{f2}(a)--\ref{f2}(c) characterize the relaxation modes through the finite-size fractal indicator
$\Gamma=-\ln(\sum_j|\psi_j|^4)/\ln L$, widely used to diagnose localization and multifractality
\cite{roy2022critical,li2023multiple,jiang2021mobility,guan2023reentrant,wang2023fate,khoudli2019critical,sarkar2021mobility,
zhang2022localization,liu2023predict}. A finite-size value of $\Gamma$ alone cannot distinguish critical states from localized states
with large localization volumes. At $\eta=0$, a trace-class cutting argument based on arbitrarily weak bonds excludes absolutely
continuous spectrum. The zero-LE sector is thus critical in the sense of vanishing LE and absent absolutely continuous spectrum,
without excluding subexponentially localized point spectrum. Likewise, positive LE alone does not establish pure point spectrum for
every phase. Unlike participation-based classifications, the exact LE partition is independent of finite-size cutoffs and isolated
boundary modes \cite{corrielli2013observation,molina2012surface}.

\begin{figure}[!tb]
    \centering
    \includegraphics[width=\columnwidth]{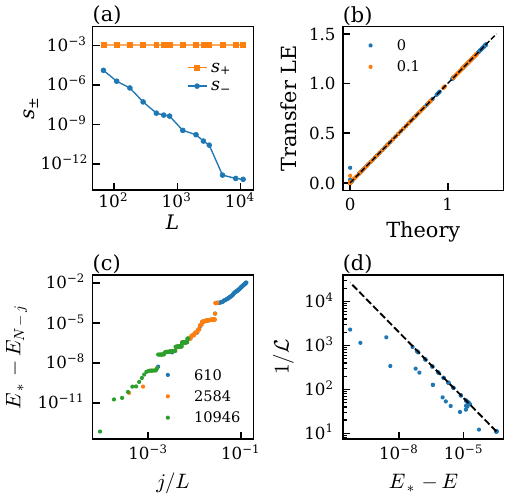}
    \caption{Spectral criticality and Lyapunov scaling. (a) Nearest fast-side ($\delta_{\mathrm f}$) and slow-side
    ($\delta_{\mathrm s}$) spacings from $E_*$ versus chain length at $\phi=0.123$. Lines guide the eye.
    (b) Numerical and analytical LEs for $\eta=0$ and $0.1$, with the diagonal indicating equality. (c) Finite-size rank
    scaling near $E_*$ on the faster-decaying side. (d) Inverse numerical LE compared with the analytical scaling
    $\xi_{\mathrm{LE}}\sim0.2/\sqrt{E_*-E}$. Panels (a), (c), and (d) use $\eta=0$. Here $J=\lambda=1$ and $\gamma=100$.}
    \label{critical}
\end{figure}

A distinctive feature of the AME is its asymmetric spectral support. Figure~\ref{critical}(a) compares the nearest fast- and slow-side
spacings, $\delta_{\mathrm f}=E_*-E_{N-1}$ and $\delta_{\mathrm s}=E_{N+1}-E_*$. As $L$ increases from 68 to 10946,
$\delta_{\mathrm f}$ decreases from $1.32\times10^{-5}$ to $6.7\times10^{-14}$, whereas $\delta_{\mathrm s}$ remains near
$1.11\times10^{-3}$. These results support a finite gap on the slow-decaying side, with only the faster-decaying modes accumulating
at $E_*$ and probing its singular Lyapunov scaling.

Defining $\delta=E_{\mathrm{th}}-E>0$, the expansion of Eq.~(\ref{le}) yields
\begin{equation}
    \mathcal L_\eta(E)\sim
    \begin{cases}
        \displaystyle\frac{\sqrt{\gamma\delta}}{2|J|},
        & \eta=0,\\[6pt]
        \displaystyle\frac{\gamma\delta}
        {8J^2\eta\sqrt{1+\eta^2}},
        & \eta>0.
    \end{cases}
    \label{eq:LEscaling}
\end{equation}

The Lyapunov length $\xi_{\mathrm{LE}}=1/\mathcal L_\eta$ consequently scales as $\xi_{\mathrm{LE}}\sim\delta^{-\nu_{\mathrm{LE}}}$,
with $\nu_{\mathrm{LE}}=1/2$ at $\eta=0$ and $\nu_{\mathrm{LE}}=1$ at fixed $\eta>0$, provided that $E_{\mathrm{th}}$ is spectrally
accessible from below. Figure~\ref{critical}(b) compares numerical LEs with Eq.~(\ref{le}), while Fig.~\ref{critical}(c) resolves the
faster-decaying modes approaching $E_*$. Their Lyapunov lengths follow the square-root prediction [Fig.~\ref{critical}(d)], subject to
the finite-orbit resolution closest to the threshold. The exact LE thus reveals distinct scaling laws controlled by the hopping zeros,
while the asymmetric spectral support determines how the AME is approached.

\begin{figure}[!tb]
    \centering
    \includegraphics[width=\columnwidth]{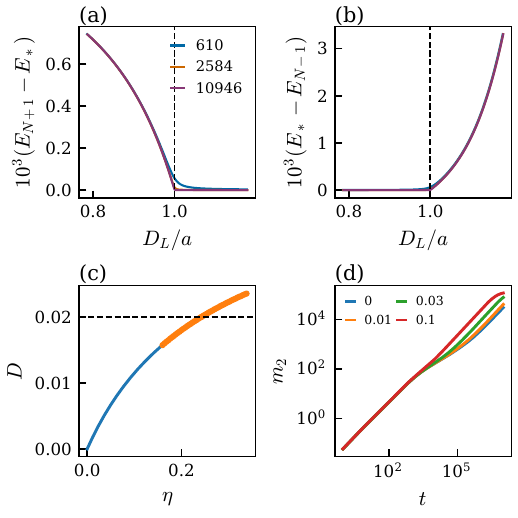}
    \caption{Transport-controlled spectral gap reversal. (a) Slow-side spacing $\delta_{\mathrm s}=E_{N+1}-E_*$ and
    (b) fast-side spacing $\delta_{\mathrm f}=E_*-E_{N-1}$ versus the finite-chain diffusivity $D_L/a$ for the indicated
    system sizes at $\phi=0.123$. Dashed lines mark resistance matching at $D_L/a=1$. (c) Exact diffusivity
    [Eq.~(\ref{diff})] and finite-chain resistance estimates (circles). (d) Mean-square displacement for different
    regularization parameters $\eta$ at $L=1220$. Here $J=\lambda=1$ and $\gamma=100$.}
    \label{reg}
\end{figure}

\emph{Transport-controlled spectral gap reversal.---}
Having established the exact LE threshold, we now examine how macroscopic transport governs the spectral support near $E_*$. For a
one-dimensional chain with unit lattice spacing, the diffusion coefficient is given by the harmonic mean of the transition rates
\cite{thomas2026onset}. For the present dimerized generator, this yields
\begin{equation}
    D(\eta)=\frac{16J^2\lambda^2\eta\sqrt{1+\eta^2}}
    {\gamma[J^2+4\lambda^2\eta\sqrt{1+\eta^2}]}.
    \label{diff}
\end{equation}
Beyond the established connection between divergent bond resistance and anomalous transport, the correlated generator reveals a
further relation between diffusivity and finite-rate spectral support. Specifically, the competition between $D$ and the uniform
transition rate $a=2J^2/\gamma$ determines which side of $E_*$ is gapped.

For $\eta>0$, we define the resistance imbalance $r=\langle b^{-1}\rangle-a^{-1}=2(D^{-1}-a^{-1})$ and the spectral detuning $s=E-E_*$.
The exact bond-current equation reduces to a discrete Laplacian with an energy-dependent potential whose spatial mean is
$2sr-s^2\langle b^{-1}\rangle/a$. As established in the Supplemental Material, spectral points sufficiently close to $E_*$ are excluded
on the side satisfying $sr>0$, whereas resistance matching ($r=0$) permits spectral accumulation on both sides. The resulting bulk
spectral structure is summarized in Table~\ref{switch}, where a gap denotes an open interval adjacent to $E_*$ without bulk spectral
support. The singular limit $\eta=0$ follows from a truncated-resistance bound.

As shown in Table~\ref{switch}, the spectral gap reverses from the slower- to the faster-decaying side as $D$ crosses $a$. The matching
condition $D=a$ gives $4\lambda^2\eta_c\sqrt{1+\eta_c^2}=J^2$, yielding $\eta_c=0.242934$ for $J=\lambda=1$.
Figures~\ref{reg}(a) and \ref{reg}(b) demonstrate this reversal through the spectral spacings $\delta_{\mathrm s}$ and
$\delta_{\mathrm f}$. At matching, both spacings decrease from approximately $6.0\times10^{-5}$ to $3.3\times10^{-6}$ as $L$ increases
from 610 to 10946, consistent with two-sided spectral accumulation in the thermodynamic limit.

\begin{table}[!t]
    \caption{Bulk spectral support near $E_*$ determined by the competition between the diffusivity $D$ and the uniform
    transition rate $a$.}
    \label{switch}
    \centering
    \begin{ruledtabular}
        \begin{tabular}{ccc}
            & $E<E_*$ & $E>E_*$ \\
            \hline
            $D<a$ & Accumulation & Gap \\
            $D=a$ & Accumulation & Accumulation \\
            $D>a$ & Gap & Accumulation \\
        \end{tabular}
    \end{ruledtabular}
\end{table}

The exact diffusivity also relates the recovery of normal diffusion to the displacement of the LE threshold. At $\eta=0$, the mean
bond resistance diverges and $D(0)=0$. Combining Eq.~(\ref{diff}) with $\Delta=E_*-E_{\mathrm{th}}=4J^2\eta^2/\gamma$ yields
\begin{equation}
    D\sim\frac{8\lambda^2}{|J|\sqrt{\gamma}}\sqrt{\Delta},
    \qquad \Delta\rightarrow0^+.
    \label{eq:diffthreshold}
\end{equation}
This square-root relation follows from the linear onset of diffusivity and the quadratic displacement of the LE threshold.
Since regularization also modifies spectral support, Eq.~(\ref{eq:diffthreshold}) describes the displacement of the analytical
threshold rather than necessarily that of a spectrally accessible mobility edge.

Figure~\ref{reg}(c) compares the exact diffusivity with finite-chain resistance estimates, while Fig.~\ref{reg}(d) illustrates the
crossover from anomalous to normal density spreading. At $\eta=0$, the quadratic zeros of the transition rates give the expected
subdiffusive scaling $m_2(t)\sim t^{2/3}$ \cite{thomas2026onset}. A finite cutoff introduces a characteristic length of order
$\eta^{-1}$, suggesting the crossover scaling $\eta^2m_2=F(\lambda^2t\eta^3/\gamma)$, tested in Fig.~S1 of the Supplemental Material.
Over $10^4<t<10^6$, the effective spreading exponents are $0.644$, $0.690$, $0.851$, and $0.990$ for $\eta=0$, $0.01$, $0.03$, and
$0.1$, respectively. These results characterize the finite-time crossover toward normal diffusion for $\eta>0$, rather than distinct
asymptotic transport phases.

An important consequence of the criterion in Table~\ref{switch} is that spectral gap reversal can occur at a fixed LE threshold.
For fixed $\eta>0$, varying $\lambda$ changes the diffusivity without shifting either $E_*$ or $E_{\mathrm{th}}$. The critical
modulation strength for gap reversal is
\begin{equation}
    \lambda_c=\frac{|J|}
    {2\sqrt{\eta\sqrt{1+\eta^2}}}.
    \label{eq:lambdac}
\end{equation}
For $\eta=0.2$, $J=1$, and $\gamma=100$, both $E_*=-0.04$ and $E_{\mathrm{th}}=-0.0416$ remain fixed as $\lambda$ crosses
$\lambda_c\simeq1.107$. Since $E_*>E_{\mathrm{th}}$, spectral points sufficiently close to $E_*$ belong to the same zero-LE sector
on either side of resistance matching. The gap reversal thus occurs entirely within the diffusive regime, without shifting the LE
threshold, revealing a reconstruction of spectral support that cannot be inferred from the LE alone.

These predictions can be tested through complementary population measurements. Patterned population decay determines $a$, while
localized density spreading determines $D$. Small population perturbations about the uniform stationary state probe the response
operator $e^{Mt}$, whose eigenvalues on the zero-sum subspace are $e^{Et}$. Resolving the eigenvalues adjacent to $e^{-2at}$ provides
a direct probe of spectral gap reversal, subject to the experimental resolution near resistance matching.

\emph{Conclusions.---}
We have established exact anomalous mobility edges and transport-controlled spectral gap reversal in dephased mosaic quasicrystals.
In the strong-dephasing regime, the correlated structure of the relaxation generator enables an exact determination of the spectral
Lyapunov exponent, revealing a modulation-independent localization threshold and distinct scaling laws governed by the hopping zeros.
Beyond spectral localization, we uncover an analytical connection between macroscopic diffusivity and spectral support at finite
decay rates. The resulting gap reversal occurs at a fixed Lyapunov threshold and entirely within the diffusive regime, establishing
a mechanism for spectral reconstruction distinct from conventional localization and transport transitions. Our findings extend the analysis of anomalous mobility edges to dissipative relaxation spectra and reveal the connection between macroscopic transport and the organizational structure of the spectrum, thereby deepening the understanding of localization and relaxation behavior in open quantum systems

\section*{Acknowledgments}
This work was supported by the National Natural Science Foundation of China (Grant Nos.~12505017, 12674355, 12504343 and 12605047) and
Beijing National Laboratory for Condensed Matter Physics (2025BNLCMPKF017). We used OpenAI's ChatGPT (GPT-6.2 and GPT-6.3) for
language polishing, figure refinement, formula checking, and numerical coding assistance. The authors take full responsibility for the
content and conclusions.

% \section*{Data Availability}
% The analytical derivations and numerical parameters are given in the main text, End Matter, and Supplemental Material.
% Authors: specify access to underlying numerical data and code before submission.
\bibliography{Localization}

\section*{End Matter}

\emph{Spectral applicability and numerical accuracy.---}
Equation~(\ref{le}) applies to the spectrum of the infinite effective generator $M$. Finite open chains may contain isolated boundary
eigenvalues within bulk spectral gaps. For $\eta=0$, the median absolute deviation between the numerical and analytical LEs on the
unfiltered energy grid is $3.62\times10^{-4}$, with a maximum deviation of $0.1515$. The fitted LE exponent is $0.494$ over
$10^{-5}<\delta<10^{-3}$ and decreases to $0.444$ when the lower cutoff is reduced to $10^{-6}$, where $\delta=E_{\mathrm{th}}-E$.
These deviations reflect the limitations of finite-orbit transfer calculations near the threshold. We therefore determine the
Lyapunov scaling exponent from the exact expansion in Eq.~(\ref{eq:LEscaling}).

\emph{Numerical mode counting.---}
To determine the mode fraction in Fig.~\ref{f2}(d), we compute the inertia of $M-xI$ using the tridiagonal pivot recursion
$q_1=M_{11}-x$ and $q_j=M_{jj}-x-W_{j-1}^2/q_{j-1}$, where $W_{j-1}$ is the transition rate across bond $(j-1,j)$.
The number of negative pivots, denoted by $\mathcal N(x)$, counts the eigenvalues below $x$, provided that the pivots are nonzero.
The number of modes in the sector $E_*<E<0$ is obtained from $\mathcal N(-\epsilon)-\mathcal N(E_*+\epsilon)$.
The numerical counts agree for $\epsilon=10^{-14}$ and $10^{-15}$ in the original physical units, yielding
$N_{\mathrm c}/L=1/2-1/L$, consistent with the exact mode partition.

\emph{Spectral resolution and population preparation.---}
For a localized initial population averaged over all injection sites, the return probability is
$P_{\mathrm{ret}}(t)=L^{-1}\operatorname{Tr}(e^{Mt})$. The pinned mode contributes $e^{E_*t}/L$, while the combined contribution
of the $N-1$ faster-decaying modes is bounded above by $(N-1)e^{E_*t}/L$. In contrast, the patterned preparation introduced in the
main text yields the population contrast $\sqrt L\,\bm u^T\bm p(t)=c\exp(E_*t)$, assigning unit weight to the pinned mode for $c=1$.
These complementary preparations distinguish the finite-rate relaxation signal from the long-time return probability, which is
dominated by the stationary and slowly decaying modes.

\emph{Singular and regularized Lyapunov scaling.---}
For $\eta>0$, the strictly positive lower bound of the transition rates prevents the trace-class cutting argument used at $\eta=0$.
According to Eq.~(\ref{eq:LEscaling}), the slope of the positive-LE branch near $E_{\mathrm{th}}$ diverges as $\eta^{-1}$ when
$\eta\rightarrow0^+$. The linear scaling requires $\delta\ll a\eta^2$, whereas the square-root dependence is recovered in the
intermediate regime $a\eta^2\ll\delta\ll a$ for $\eta\ll1$. Extracting the Lyapunov exponent therefore requires resolving both the
appropriate detuning window and the local spectral support. At fixed $\eta>0$, the exact diffusivity in Eq.~(\ref{diff}) provides
an independent transport scale through $m_2(t)\sim2Dt$ in the diffusive regime before boundary saturation.

\emph{Resistance matching at fixed regularization.---}
To distinguish spectral reconstruction from a displacement of the LE threshold, we calculate the adjacent spectral spacings
$\delta_{\mathrm f}=E_*-E_{N-1}$ and $\delta_{\mathrm s}=E_{N+1}-E_*$ at fixed $\eta=0.2$, with $N=L/2$. The results in
Table~\ref{tab:fixedeta} are obtained at $\phi=0.123$, using the unrounded matching value $\lambda_c$ from Eq.~(\ref{eq:lambdac}).
Throughout the calculation, $E_*=-0.04$ and $E_{\mathrm{th}}=-0.0416$ remain fixed.

\begin{table}[t]
    \caption{Finite-size scaling of the fast- and slow-side spectral spacings at fixed $\eta=0.2$.
    The matching coupling $\lambda_c$ is given by Eq.~(\ref{eq:lambdac}).
    Other parameters are $J=1$, $\gamma=100$, and $\phi=0.123$.}
    \label{tab:fixedeta}
    \centering
    \begin{ruledtabular}
        \begin{tabular}{cccc}
            $\lambda$ & $L$ & $\delta_{\mathrm f}$ & $\delta_{\mathrm s}$ \\
            \hline
            $0.8$ & $610$   & $1.157\times10^{-6}$ & $2.282\times10^{-3}$ \\
            $0.8$ & $2584$  & $6.460\times10^{-8}$ & $2.282\times10^{-3}$ \\
            $0.8$ & $10946$ & $3.600\times10^{-9}$ & $2.281\times10^{-3}$ \\
            $\lambda_c$ & $610$   & $5.031\times10^{-5}$ & $5.130\times10^{-5}$ \\
            $\lambda_c$ & $2584$  & $1.198\times10^{-5}$ & $1.203\times10^{-5}$ \\
            $\lambda_c$ & $10946$ & $2.833\times10^{-6}$ & $2.836\times10^{-6}$ \\
            $1.4$ & $610$   & $1.823\times10^{-3}$ & $2.828\times10^{-6}$ \\
            $1.4$ & $2584$  & $1.823\times10^{-3}$ & $1.578\times10^{-7}$ \\
            $1.4$ & $10946$ & $1.823\times10^{-3}$ & $8.795\times10^{-9}$ \\
        \end{tabular}
    \end{ruledtabular}
\end{table}

For $\lambda<\lambda_c$, the slow-side spacing remains finite while the fast-side spacing decreases with $L$. The opposite behavior
occurs for $\lambda>\lambda_c$. At resistance matching, both spacings decrease approximately as $L^{-1}$, consistent with the bulk
spectral structure summarized in Table~\ref{switch}. A nonvanishing limiting spacing indicates a spectral gap for the investigated
termination, although isolated boundary modes may affect this inference for other terminations. The exclusion argument in the
Supplemental Material applies uniformly to complete dimers and does not require exact equality of the finite-size spacings at matching.

\emph{Physical origin of spectral gap reversal.---}
For strictly positive transition rates, the local resistance imbalance $R_m=b_m^{-1}-a^{-1}$ can have either sign, while its spatial
average is $r=\langle R_m\rangle=2(D^{-1}-a^{-1})$. The pinned mode has zero population gradient across every modulated bond, making
its eigenvalue $E_*$ independent of $b_m$. For neighboring modes, the bond-current equation introduces the inverse rates $b_m^{-1}$
into the reduced spectral problem. The resulting linear term $2sR_m$, with $s=E-E_*$, changes sign across $E_*$. At resistance matching,
its spatial average vanishes, while the remaining quadratic contribution has the same negative sign for both detunings.
As established in the Supplemental Material, this structure accounts for the reversal of spectral exclusion and accumulation
as $D$ crosses $a$.

The pinned mode persists under arbitrary changes of the modulated transition rates. Whereas the exact LE in Eq.~(\ref{le}) relies
on the specific harmonic structure of the present modulation, the resistance-based argument extends to continuous, strictly
positive rates generated by an irrational rotation.

\begin{figure}[!tb]
    \centering
    \includegraphics[width=\columnwidth]{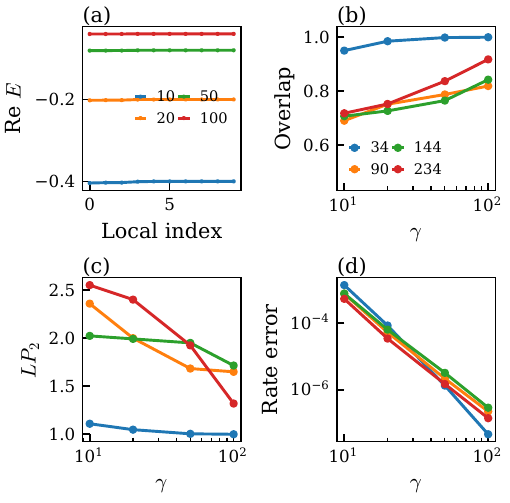}
    \caption{Finite-dephasing test of the pinned population pattern. (a) Ten Liouvillian eigenvalues closest to the
    predicted relaxation eigenvalue for four dephasing strengths at $L=234$. (b) Maximum overlap with the exact
    population pattern, (c) normalized diagonal participation $LP_2$, and (d) absolute real-rate deviation from the
    fourth-order prediction for the selected eigenoperator. The system sizes indicated in (b) also apply to (c) and (d).
    Here $J=\lambda=1$ and $\eta=\phi=0$.}
    \label{full}
\end{figure}

\emph{Validity at finite dephasing.---}
To assess the effective description at finite dephasing, we calculate the ten eigenoperators of the full Liouvillian closest to
the predicted relaxation eigenvalue [Fig.~\ref{full}(a)]. Figures~\ref{full}(b)--\ref{full}(d) characterize the eigenoperator with
the largest overlap with the pinned population pattern through its overlap, diagonal participation, and absolute real-rate
deviation from the fourth-order prediction. At $\gamma=100$, the maximum overlap varies nonmonotonically with $L$, taking values
of $0.9997$, $0.8183$, and $0.9174$ for $L=34$, $90$, and $234$, respectively. The decreasing spacings between neighboring relaxation
eigenvalues make the eigenoperator more sensitive to finite-dephasing corrections than its decay rate. These results support the
effective description at the investigated sizes but do not establish its uniform validity in the thermodynamic limit at fixed
finite $\gamma$.

Unlike the conventional Liouvillian gap, which characterizes the slowest nonstationary decay and can depend on reservoir geometry
\cite{zhou2022exponential,lacerda2021dephasing}, the spectral gap investigated here occurs near the finite relaxation eigenvalue
$E_*$. In the effective generator, the pinned mode has spectral rank $N=L/2$ and lifetime $|E_*|^{-1}$. Its contribution to the
relaxation signal depends on the initial preparation \cite{wei2026quantum,song2026quantum,xu2026strong}. At finite $\gamma$,
higher-order corrections may remain small relative to $|E_*|$ while exceeding the adjacent spacings $\delta_{\mathrm f}$ and
$\delta_{\mathrm s}$, resulting in a superposition of several decay components in the population contrast. Establishing spectral
gap reversal beyond the strong-dephasing regime therefore requires resolving the nearby Liouvillian modes and their spectral
weights in the thermodynamic limit.

\end{document}